\documentclass[12pt]{article}
\usepackage[margin=0.95in]{geometry}
\usepackage{xcolor}
\usepackage{amsmath,amssymb}
\usepackage{graphicx}
\usepackage[colorlinks=true,linkcolor=blue!50!black,citecolor=blue!50!black,urlcolor=blue!50!black]{hyperref}
\usepackage{microtype}
\newcommand{\ii}{\mathrm{i}}

\newcommand{\pa}{\partial}
\newcommand{\GG}{\mathcal{G}}

\title{\bf Analytic solutions for boson stars\\ in 2+1 dimensions}
\author{Jorge G.~Russo\\[4pt]
{\small Instituci\'o Catalana de Recerca i Estudis Avan\c{c}ats (ICREA),}\\
{\small Pg.~Lluis Companys, 23, 08010 Barcelona}\\
{\small Departament de F\'{\i}sica Qu\`antica i Astrof\'{\i}sica and Institut de Ci\`encies del Cosmos,}\\
{\small Universitat de Barcelona, Mart\'{\i} i Franqu\`es, 1, 08028 Barcelona, Spain}\\
{\small \texttt{jorge.russo@icrea.cat}}}
\date{}

\begin{document}
\maketitle

\begin{abstract}
We construct exact, regular solutions of three-dimensional Einstein gravity  coupled to massless complex scalar fields, describing  boson stars in $2+1$ dimensions. The solutions are obtained by reducing the theory to an exactly solvable two-dimensional dilaton gravity model coupled to scalar fields.
The resulting geometries exhibit an oscillatory curvature with exponentially decaying amplitude, while the quasi-local deficit angle approaches $2\pi $ asymptotically. 
Massive geodesics exhibit gravitational confinement: circular orbits exist only within a light ring, and all such orbits are stable.  
In addition to the static configurations, we obtain exact time-dependent solutions, including a breathing star, which generalizes the static geometry, and an exact bounce describing the implosion and subsequent re-expansion of a circular shell of matter with finite energy.

\end{abstract}

%------------------------------------------------------------------
\section{Introduction}
%------------------------------------------------------------------
Boson stars are self-gravitating, coherent configurations of a complex scalar field whose phase typically rotates with a definite frequency, $\Psi=\phi(r)e^{\ii\omega t}$, while the energy-momentum tensor and the geometry remain stationary. Since the pioneering works of Kaup and of Ruffini and Bonazzola \cite{Kaup,RB}, they have become paradigmatic examples of solitonic objects in general relativity. 
For a massive free field, boson stars exist for $\omega $ below the mass $m$. They are exponentially localized and form a one-parameter family with a maximum mass of order
 $M_{\rm Pl}^2/m$. This mass may be raised by self-interactions  \cite{CSW}. Alternatively, real fields lead to long-lived oscillating configurations (oscillatons) \cite{SeidelSuen}. 
Reviews can be found in \cite{Jetzer,SchunckMielke,LieblingPalenzuela}. 
Beyond their role as simple models of compact objects, boson stars are of interest as models for ultralight dark matter halos \cite{HuBarkana,HOTW}, and as laboratories for nonlinear gravitational dynamics, in particular for questions of stability, critical behavior and collapse.

The three-dimensional ($2+1$) version of the problem is a natural testing ground. Three-dimensional Einstein gravity has no propagating gravitons. Static sources produce conical geometries with a deficit angle proportional to the mass \cite{DJtH}. Boson stars in 2+1 dimensions have been considered by several authors: exact solutions in a special limit of infinite self-interaction  were found in \cite{SS1,SS3}, while
numerical solutions have been discussed in \cite{AR2,StotynChanona}.
Higher-dimensional generalizations, including supersymmetric $Q$-balls and the radial instability of minimal boson stars, appear in \cite{HartmannRiedel,Franzin}.

Most of these results rely on numerical integration of the Einstein--Klein--Gordon equations, with the exception of special limits \cite{SS1,SS3}. Analytic solutions are valuable for several reasons: they allow one to track exactly how the mass, the charge and the geometry depend on the parameters, to examine the global structure and
different possible regimes, to compute orbits with  controlled calculations, and to study perturbations analytically. The purpose of this note is to present a family of exact boson stars in 2+1 dimensions supported by massless scalar fields. The key observation is that, upon dimensional reduction to 1+1 dimensions, this theory becomes the exactly solvable gravity model  discussed in \cite{Russo18}, originally motivated by the study of colliding gravitational plane waves in 3+1 dimensions \cite{ER,Szekeres}.
%and is related to solvable string $\sigma$-models \cite{Tseytlin,PRT}. 
A regular static solution supported by massless scalars was noted in \cite{Russo18} in a four-dimensional context; here we reinterpret it as a boson star in three dimensions, derive its properties, including its circular geodesics, and present new exact time-dependent solutions  with circular symmetry.

\section{From four to 2+1 dimensions}\label{sec:reduction}
%------------------------------------------------------------------
We start from four-dimensional Einstein gravity coupled to $N$ free massless scalar fields \cite{Russo18},
\begin{equation}
S=\frac{1}{2\kappa^2}\int d^4x\sqrt{-G}\,\Big(R^{(4)}-2\,\pa_\mu\phi^I\pa^\mu\phi^I\Big)\,,\qquad I=1,\dots,N\,.
\label{S4}
\end{equation}
We consider configurations with a spacelike translational Killing vector $\pa_z$ and the metric ansatz
\begin{equation}
ds^2=g_{ij}(x)\,dx^idx^j+e^{2f(x)}dz^2\,,\qquad \phi^I=\phi^I(x^i)\,,\qquad i,j=1,2,3\,,
\label{ansatz4}
\end{equation}
where $g_{ij}$ is a three-dimensional metric (with signature $-++$), and $f$ is a scalar field in three dimensions. The  curvature is
\begin{equation}
R^{(4)}=R-2\big(\nabla^2 f+(\nabla f)^2\big)=R-2e^{-f}\nabla^2e^{f}\,,
\label{R4}
\end{equation}
where $R$, $\nabla$ refer to $g_{ij}$. Since $\sqrt{-G}=e^f\sqrt{-g}$ and $e^f\big(\nabla^2f+(\nabla f)^2\big)=\nabla^2e^f$ is a total derivative, integration over $z$ (of length $L$) gives
\begin{equation}
S=\frac{1}{2\kappa_3^2}\int d^3x\sqrt{-g}\,e^{f}\Big(R-2\,\pa_i\phi^I\pa^i\phi^I\Big)\,,\qquad \kappa_3^2=\frac{\kappa^2}{L}\, .
\label{S3}
\end{equation}
%up to a boundary term, which is cancelled by the Gibbons--Hawking term of \eqref{S4}. 
%The field equations following from \eqref{S3} are
%\begin{equation}
%\nabla^2 e^f=0\,,\qquad R_{ij}-e^{-f}\nabla_i\nabla_je^f=2\,\pa_i\phi^I\pa_j\phi^I\,,\qquad \nabla_i\big(e^f\nabla^i\phi^I\big)=0\,.
%\label{eom3}
%\end{equation}
%They coincide with the four-dimensional equations $R^{(4)}_{\mu\nu}=2\pa_\mu\phi^I\pa_\nu\phi^I$: the $zz$ component gives $\nabla^2e^f=0$.

The action \eqref{S3} has a non-canonical coupling $e^f$, so it is convenient to go to the Einstein frame by the Weyl rescaling $g_{ij}=e^{-2f}\hat g_{ij}$. In three dimensions
\begin{equation}
\sqrt{-g}\,e^f R=\sqrt{-\hat g}\,\big(\hat R+4\hat\nabla^2f-2(\hat\nabla f)^2\big)\,,\qquad \sqrt{-g}\,e^f g^{ij}=\sqrt{-\hat g}\,\hat g^{ij}\,,
\end{equation}
so that, dropping the total derivative $\hat\nabla^2 f$,
\begin{equation}
S=\frac{1}{2\kappa_3^2}\int d^3x\sqrt{-\hat g}\,\Big(\hat R-2\,\hat g^{ij}\pa_if\pa_jf-2\,\hat g^{ij}\pa_i\phi^I\pa_j\phi^I\Big)\,.
\label{S3E}
\end{equation}
This describes three-dimensional Einstein gravity minimally coupled to $N+1$ free massless scalar fields, namely $f$ and $\phi^I$. The equations of motion are 
\begin{equation}
\hat R_{ij}=2\,\pa_if\pa_jf+2\,\pa_i\phi^I\pa_j\phi^I\,,\qquad \hat\nabla^2f=0\,,\qquad\hat\nabla^2\phi^I=0\,.
\label{eomE}
\end{equation}
%One checks that \eqref{eomE} follows from \eqref{eom3} using $\nabla^2e^f=0$. 
%In this frame the scalar $f$ (the size of the compact direction $z$) is on the same footing as the matter scalars.
We will use two of the matter scalars to build a complex field,
\begin{equation}
\psi\equiv\phi^1+\ii\,\phi^2\,,
%\qquad \pa_i\phi^I\pa_j\phi^I\supset \tfrac12\big(\pa_i\psi\,\pa_j\bar\psi+\pa_j\psi\,\pa_i\bar\psi\big)\,,
\end{equation}
and set the remaining $\phi^I$ to zero. The action then has a global $U(1)$ symmetry $\psi\to e^{\ii\alpha}\psi$ with conserved Noether charge, as in standard boson stars, but with no mass term and no potential.

\bigskip

In the general case, the field equations form a coupled system of nonlinear partial differential equations for the metric components and scalar fields, for which a general solution in closed form is not available. We therefore focus on circularly symmetric configurations. As will be demonstrated in the following section, the resulting system can be mapped onto an exactly solvable model. This correspondence enables us to obtain the most general time-dependent solutions compatible with circular symmetry.

%------------------------------------------------------------------
\section{Reduction to 1+1 dimensions and the solvable model}\label{sec:2d}
%------------------------------------------------------------------

We now perform a second dimensional reduction. Returning to the frame used in \eqref{S3}, we write
\begin{equation}
ds^2_{(3)}=g_{ab}(x^a)\,dx^adx^b+e^{2h(x^a)}d\theta^2\,,\qquad a,b=1,2\,,
\label{ansatz2}
\end{equation}
with all fields independent of $\theta $. 
%The same warped-product formula gives $\sqrt{-g_3}=e^h\sqrt{-g}$ and $R_{(3)}=R-2\big(\nabla^2h+(\nabla h)^2\big)$, where now $R$, $\nabla$ refer to $g_{ab}$. Since $e^{h}(\nabla^2h+(\nabla h)^2)=\nabla^2e^h$, the extra term is $-2\,e^f\nabla^2e^h=2\,e^{f+h}\nabla f\!\cdot\!\nabla h+\text{(total derivative)}$, and we obtain, with $\kappa_2^2=\kappa_3^2/L_y$ and $L_y=2\pi$,
The resulting action is
\begin{equation}
S=\frac{1}{2\kappa_2^2}\int d^2x\sqrt{-g}\;e^{f+h}\Big(R+2\,\nabla f\!\cdot\!\nabla h-2\,\pa_a\phi^I\pa^a\phi^I\Big)\,,
\qquad \kappa_2^2=\frac{\kappa_3^2}{2\pi}\ .
\label{S2f}
\end{equation}
It is convenient to introduce the dilaton $\Phi$ and the scalar $\varphi$ by
\begin{equation}
f=-\Phi-\varphi\,,\qquad h=-\Phi+\varphi\, .
\label{dict}
\end{equation}
In terms of these fields, the original four-dimensional metric takes the form
\begin{equation}
ds^2=g_{ab}dx^adx^b+e^{-2\Phi}\big(e^{2\varphi}dy^2+e^{-2\varphi}dz^2\big)\, ,\qquad y\equiv\theta\ .
\label{ansatz4b}
\end{equation}
Then \eqref{S2f} becomes (setting $\kappa_2=1$)
\begin{equation}
S=\int d^2x\sqrt{-g}\,e^{-2\Phi}\Big(R+2\,\pa_a\Phi\pa^a\Phi-2\,\pa_a\varphi\pa^a\varphi-2\,\pa_a\phi^I\pa^a\phi^I\Big)\, .
\label{S2}
\end{equation}
This is precisely the two-dimensional model studied in \cite{Russo18}, describing dilaton gravity coupled to $N+1$ scalar fields.

In the conformal gauge $ds^2=-e^{2\sigma}dx^+dx^-$, $x^\pm=t\pm r$, one has $R=8e^{-2\sigma}\pa_+\pa_-\sigma$, and the field redefinition
\begin{equation}
u=e^{-2\Phi}\,,\qquad v=-\sigma+\frac{\Phi}{2}\,,
\label{uv}
\end{equation}
brings the action to the simple form \cite{Russo18}
\begin{equation}
S=4\int dx^+dx^-\Big(\pa_+u\,\pa_-v+u\,\pa_+\phi^J\pa_-\phi^J\Big)\, ,
\label{S5}
\end{equation}
where  $J=1,\dots,N+1$ and we have defined $\phi^{N+1}\equiv\varphi$.
This can also be viewed as a nonlinear $\sigma$-model whose target space is a homogeneous pp-wave in Baldwin--Jeffery--Rosen coordinates \cite{PRT}. The equation of motion for $v$ gives 
$$\pa_+\pa_-u=0\ \quad \implies\ \quad u=u_+(x^+)+u_-(x^-)\ , 
$$
and the remaining equations and constraints are
\begin{align}
&\pa_+\pa_-v=\pa_+\phi^J\pa_-\phi^J\,,\qquad \pa_+(u\pa_-\phi^J)+\pa_-(u\pa_+\phi^J)=0\,,\label{eq6a}\\
&\pa_\pm^2u+2\,\pa_\pm u\,\pa_\pm v+2u\,\pa_\pm\phi^J\pa_\pm\phi^J=0\,.\label{eq6b}
\end{align}
In terms of $u$ and $v$ the four-dimensional metric reads 
$$
ds^2=-\frac{e^{-2v}}{\sqrt u}dx^+dx^-+u(e^{2\varphi}dy^2+e^{-2\varphi}dz^2)\ .
$$
Hence, from \eqref{dict}, the three-dimensional metric and the scalar $f$ are
\begin{equation}
ds^2_{(3)}=\frac{e^{-2v}}{\sqrt u}\,(-dt^2+dr^2)+u\,e^{2\varphi}d\theta^2\,,\qquad e^{2f}=u\,e^{-2\varphi}\,.
\label{dict3}
\end{equation}
%The most general solution to \eqref{genereq} has been given in  \cite{Russo18}.
The model is solvable because $u$ is an harmonic function,  the matter equations are linear once $u$ is given, and $v$ follows by quadrature. Therefore every solution of the exactly solvable model is a solution of the 2+1 system \eqref{S3E} with a Killing vector $\pa_\theta$.

\medskip

By a conformal transformation one may take $u$ linear in the coordinates. The choice relevant for static or collapsing-shell geometries is $u=2r=x^+-x^-$. Then \eqref{eq6a}--\eqref{eq6b} become
\begin{align}
&r\,(\pa_t^2-\pa_r^2)\phi^J-\pa_r\phi^J=0\,,\label{e7}\\
&(\pa_t^2-\pa_r^2)v=\pa_t\phi^J\pa_t\phi^J-\pa_r\phi^J\pa_r\phi^J\,,\label{e8}\\
&\pa_tv+2r\,\pa_t\phi^J\pa_r\phi^J=0\,,\label{e9}\\
&\pa_rv+r\,\big(\pa_t\phi^J\pa_t\phi^J+\pa_r\phi^J\pa_r\phi^J\big)=0\,,\label{e10}
\end{align}
where \eqref{e9} and \eqref{e10} follow from the sum and difference of the two constraints \eqref{eq6b}, and imply \eqref{e8}.

We will turn on the scalars $\varphi\equiv \phi^{N+1}$  and $\psi\equiv \phi^1+\ii\phi^2$.
Choosing the particular solution
\begin{equation}
    \varphi=\tfrac12\ln\tfrac r2\ ,
\end{equation}
we obtain $g_{\theta\theta}=u\, e^{2\varphi}=r^2$. 
%This will ensure regularity at $r=0$.

Consider now the equation \eqref{e7} for $\psi(r,t)$. For each Fourier mode, the resulting radial equation is a Bessel equation: 
for $\psi\sim e^{\ii\omega t}\tilde\phi(r)$ the regular solution is $J_0(\omega r)$. The other solution  $Y_0(\omega r)$ has a logarithmic singularity and will not be considered here. The most general regular solution is therefore
\begin{equation}
\label{foursol}
\psi=\int_0^\infty dk\,J_0(kr)\big[\alpha(k)e^{\ii kt}+\beta(k)e^{-\ii kt}\big] \ ,
\end{equation}
with the metric
\begin{equation}
    ds^2=e^{2\sigma(t,r)}(-dt^2+dr^2)+r^2d\theta^2\ ,
    \label{metrica1}
\end{equation}
and $\sigma(t,r)$ determined by the equations,
\begin{equation}
\pa_r\sigma=r\big(|\pa_t\psi|^2+|\pa_r\psi|^2\big)\,,\qquad
\pa_t\sigma=2r\,{\rm Re}\big(\pa_t\psi\,\pa_r\bar\psi\big)\,.
%\qquad\sigma(t,0)=0\,.
\label{dyn}
\end{equation}
We impose the boundary condition $\sigma(t,0)=0$, which is necessary for regularity at $r=0$. Note that scalar $f$ is constant, $e^f=2$
(thus $\hat g=4 g$; this constant rescaling only changes the overall normalization of the action).

\section{The static boson star}

We first consider a static, regular solution supported by scalar fields:
\begin{equation}
\psi=\phi^1+\ii\phi^2=a\,J_0(\omega r)\,e^{\ii\omega t}\,,
\label{sol14}
\end{equation}
\begin{equation}
\sigma(r)=a^2\,\GG(\omega r)\,,\qquad \GG(x)\equiv x^2\big(J_0(x)^2+J_1(x)^2\big)-x\,J_0(x)J_1(x)\,.
\label{vbar}
\end{equation}
This solution was previously obtained in  \cite{Russo18} in the context of the four-dimensional theory, where it was interpreted as a cylindrical stationary wave.
In the present context, it provides an exact solution of three-dimensional gravity coupled to a free massless complex scalar field. It satisfies the equations
\begin{equation}
R_{ij}=\pa_i\psi\,\pa_j\bar\psi+\pa_j\psi\,\pa_i\bar\psi\,,\qquad\nabla^2\psi=0\ .
\label{eomsimple}
\end{equation}
A simple generalization, already noted in \cite{Russo18}, is to consider several complex scalar fields $\psi_k=a_kJ_0(\omega_kr)e^{\ii\omega_kt}$ with different frequencies. Since \eqref{e10} is additive, one gets $\sigma(r)= \sum_k a_k^2\,\GG(\omega_kr)$ and the geometry stays static
and regular at $r=0$.

\begin{figure}[t]
\centering
 \includegraphics[width=0.5\textwidth]{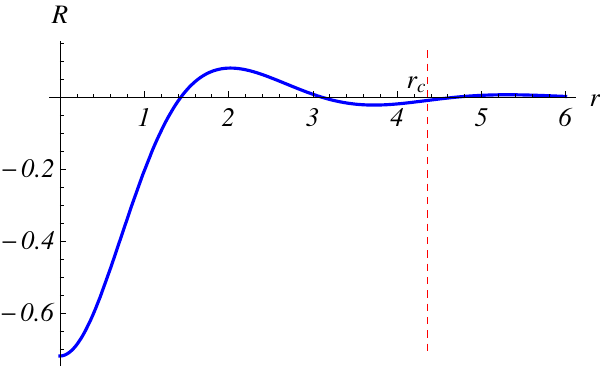}
 \caption{Scalar curvature of the geometry \eqref{metrica1}, \eqref{vbar}. Here $\omega=1$, $a=0.6$. The curvature exhibits oscillations with an amplitude decaying exponentially as $\sim e^{-r/r_c}$, with $\omega r_c=\pi/(2a^2)$.}
\label{fig:curva}
\end{figure}

%------------------------------------------------------------------
\subsection{Geometry of the solution}\label{sec:geometry}
%------------------------------------------------------------------

 Near $x=0$  the  Bessel functions have the behavior
$J_0(x)\approx  1-x^2/4$, $J_1(x)\approx  x/2$. This gives
\begin{equation}
e^{2\sigma}=1+a^2\omega^2r^2+O(r^4)\,.
\end{equation}
Therefore the metric is smooth at $r=0$ with no conical singularity ($\sigma(0)=0$ and $g_{\theta\theta}=r^2$). From \eqref{eomsimple} one finds  the following Ricci tensor components  in the coordinates $(t,r,\theta)$, 
$$
R_{tt}=2a^2\omega^2J_0(\omega r)^2\ , \quad R_{rr}=2a^2\omega^2J_1(\omega r)^2\ ,\quad R_{\theta\theta}=0\ .
$$
The Ricci scalar is
\begin{equation}
R=-2\,e^{-2\sigma}\sigma''= 2a^2\omega^2\big(J_1(\omega r)^2-J_0(\omega r)^2\big)\,e^{-2\sigma(r)}\,.
\label{Rscalar}
\end{equation}
Near the origin, $R\approx -2a^2\omega^2$. As $r$ is increased, the scalar curvature oscillates between positive and negative values, with an exponentially decaying amplitude
(see fig. \ref{fig:curva}). Since in three dimensions the Riemann tensor is determined by the Ricci tensor, the geometry is free of curvature singularities for all $r$. The metric  has no horizon as $g_{tt}<0$ everywhere.
This is consistent with the fact that, in 2+1 dimensions without a cosmological constant, localized matter sources produce conical defects rather than black hole geometries.

\bigskip

Let us now consider the asymptotic region. For  $x\gg 1$, the Bessel functions approach the asymptotic form
\begin{equation}
J_0(x)\approx\sqrt{\frac{2}{\pi x}}\, \cos\big(x-\frac{\pi}{4}\big)\ ,\quad J_1(x)\approx\sqrt{\frac{2}{\pi x}}\, \sin\big(x-\frac{\pi}{4}\big)\ ,\quad 
J_0^2+J_1^2\approx  \frac{2}{\pi x}\ .
\end{equation}
Consequently
$\sigma (r)\approx 2a^2\omega r/\pi$. Hence 
\begin{equation}
ds^2\approx e^{\frac{4}{\pi}\, a^2\omega r}\big(-dt^2+dr^2\big)+r^2d\theta^2\, ,\qquad {\rm for}\ \  \omega r\gg 1 .
\label{asym}
\end{equation}
The scalar curvature vanishes at infinity. However, the metric approaches neither Minkowski space nor a conical geometry. 
Both the redshift factor $-g_{tt}$ and the radial metric component $g_{rr}$ grow exponentially.
 The proper radial distance is 
$$
\rho(r)=\int_0^re^{\sigma}dr'\approx \frac{\pi}{2a^2\omega}\,e^{2a^2\omega r/\pi}\ .
$$
Conversely, the radial coordinate $r$ grows logarithmically with the proper distance $\rho $.
\begin{equation}
r\approx \frac{\pi}{2a^2\omega}\,\ln\rho\,.
\end{equation}
The spatial slices are $ds^2\approx d\rho^2+r^2(\rho)d\theta^2 $. The  quasi-local deficit angle 
can be formally defined as  
\begin{equation}
    \delta(r)\equiv2\pi\,(1-\pa_\rho r(\rho))=2\pi\,(1-e^{-\sigma(r)})\ .
\end{equation}
This increases
 monotonically from $0$ at the center to $2\pi$ as $r\to\infty$, approaching to $2\pi$ exponentially fast, $1-\delta/2\pi\approx  e^{-2a^2\omega r/\pi}$. 
%Therefore the spatial slices become asymptotically cylindrical. 

\begin{figure}[t]
\centering
 \begin{tabular}{cc}
 \includegraphics[width=0.4\textwidth]{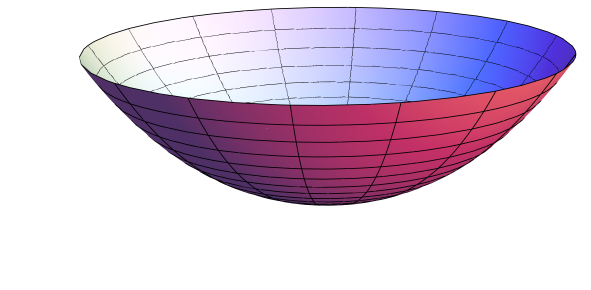}&
  \qquad\includegraphics[width=0.4\textwidth]{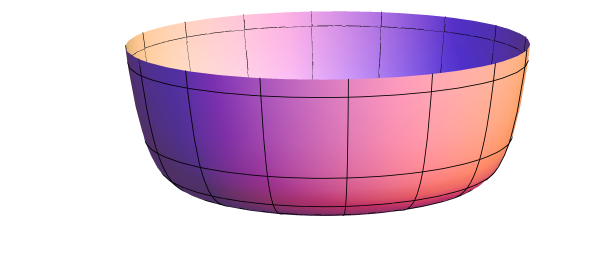}\\
 (a)&(b)
  \end{tabular}
\caption{Embedding of the spatial geometry in 3D space $(r,\theta, Z)$, with $Z$ denoting the vertical axis ($a=\omega=1$). (a) Geometry for $r<r_c$. (b) Geometry for $r< 15 r_c$.}
\label{fig:emb}
\end{figure}

The full spatial geometry can be visualized through its exact embedding in three-dimensional Euclidean space, with coordinates $(r,\theta,Z)$.
This is shown in fig. \ref{fig:emb}. The characteristic size of the core is $r_c\sim\pi/(2a^2\omega)$.
In contrast to the Ricci scalar \eqref{Rscalar}, which exhibits oscillations between positive and negative values, the scalar curvature of the two-dimensional spatial metric is positive everywhere ($R^{(2)}=2e^{-2\sigma}(\partial_r\sigma)/r$, cf. \eqref{dyn}).

\bigskip

From the expression of the  stress-energy tensor, 
$$
T_{ij}=\kappa_3^{-2}\big(\pa_i\psi\pa_j\bar\psi+\pa_j\psi\pa_i\bar\psi-g_{ij}\,\pa_k\psi\pa^k\bar\psi\big)\ ,
$$
we find the following simple formulas for the energy density and pressures
\begin{equation}
\varepsilon=p_r=\frac{a^2\omega^2}{\kappa_3^2}\,e^{-2\sigma}\big(J_0^2+J_1^2\big)\,,\qquad p_\theta=-\frac{R}{2\kappa_3^2}\, .
\label{stress}
\end{equation}
Thus the energy density is positive and $p_r=\varepsilon$, as expected for a free massless field. 
The total energy inside a circle of radius $r$ is
\begin{equation}
M(r)\equiv\int_{r'<r}\varepsilon\,d{\cal A}=\frac{\delta(r)}{\kappa_3^2}=\frac{2\pi}{\kappa_3^2}\big(1-e^{-\sigma(r)}\big)\,,\qquad d{\cal A}=e^{\sigma}\,r\,dr\,d\theta\,.
\label{mass}
\end{equation}
The total mass, defined as the integral of the proper energy density over the entire spatial geometry, is therefore finite:
\begin{equation}
M_\infty=\frac{2\pi}{\kappa_3^2}\,,\qquad\text{independently of }a\text{ and }\omega\, .
\label{Minf}
\end{equation}
This is the maximal mass corresponding to a deficit angle of $2\pi$ in three-dimensional gravity. \cite{DJtH}.
Note that the approach to this value is exponentially fast, $1-M(r)/M_\infty=e^{-\sigma(r)}\approx  e^{-2a^2\omega r/\pi}$, so the gravitational mass is concentrated in a core of size $r_c\sim\pi/(2a^2\omega)$. Correspondingly the proper energy density \eqref{stress} decays exponentially,
\begin{equation}
\varepsilon\approx \frac{2a^2\omega}{\pi\kappa_3^2\,r}\,e^{-4a^2\omega r/\pi}\,,\qquad\text{whereas}\qquad T_{tt}=e^{2\sigma}\varepsilon=\frac{a^2\omega^2}{\kappa_3^2}\big(J_0^2+J_1^2\big)\approx \frac{2a^2\omega}{\pi\kappa_3^2\,r}\ .
\label{Ttt}
\end{equation}

\subsection{Geodesics}  

Null radial geodesics satisfy $t=\pm r+$const. They need an infinite affine parameter to reach $r=\infty$, since $d\lambda\propto e^{2\sigma}dt$ grows exponentially along the ray. Timelike geodesics with conserved energy $\mathcal E$ and zero angular momentum obey 
$$
\dot r^2=\mathcal E^2e^{-4\sigma}-e^{-2\sigma}\ .
$$
They have a turning point where $e^{\sigma}=\mathcal E$. This shows that massive particles are confined by the growing redshift factor. Thus the geometry acts as a gravitational ``box'' without any cosmological constant.

\smallskip\noindent\emph{Circular orbits.} The static metric has two Killing vectors, so a timelike geodesic  has conserved $\mathcal E=e^{2\sigma}\dot t$ and $\ell =r^2\dot\theta$ (with  dot $=d/d\tau$). The radial equation can then be written as
\begin{equation}
\dot r^2=e^{-4\sigma}\big(\mathcal E^2-V(r)\big)\,,\qquad V(r)=e^{2\sigma}\Big(1+\frac{\ell^2}{r^2}\Big)\,.
\label{Veff}
\end{equation}
Circular orbits satisfy 
\begin{equation}
    V(r)={\mathcal E}^2\ ,\qquad V'(r)=0\ .
\label{condi}
\end{equation} 
Define
\begin{equation}
{\rm v}^2(r)\equiv r\sigma'(r)=a^2\,\omega^2 r^2\big(J_0^2(\omega r)+J_1^2(\omega r)\big)\,.
\label{vorb}
\end{equation}
Solving the conditions \eqref{condi}, we find
\begin{equation}
\ell=r\,\gamma {\rm v}\ ,\qquad  {\mathcal E}=\gamma\,e^{\sigma}\ , \ \qquad \gamma\equiv (1-{\rm v}^2)^{-1/2}\ .
\end{equation}
Thus ${\rm v}$ is the orbital velocity measured by a static observer. The angular velocity with respect to the Killing time is
\begin{equation}
\Omega\equiv\frac{d\theta}{dt}=a\,\omega\,\sqrt{J_0^2(\omega r)+J_1^2(\omega r)}\;e^{a^2\GG(\omega r)}\,.
\label{Omega}
\end{equation}
%In what follows we discuss some salient properties.

Circular orbits require ${\rm v}<1$. Since $\frac{d}{dx}\big[x^2(J_0^2+J_1^2)\big]=2xJ_0^2\ge0$,  ${\rm v}^2(r)$  increases monotonically from $0$ to $\infty$, with plateaus at the zeros of $J_0$. Consequently, there is a unique radius $r_{\rm ph}$ with ${\rm v}(r_{\rm ph})=1$, i.e.\ $a^2x^2(J_0^2+J_1^2)=1$. At $r_{\rm ph}$ there is a circular null geodesic (a photon circle), and $\mathcal E,\ell\to\infty$ as $r\to r_{\rm ph}$.
 Timelike circular orbits exist for every $r<r_{\rm ph}$ and for no $r>r_{\rm ph}$. \emph{Thus, the light ring provides an outer boundary for timelike circular orbits. }
This behavior contrasts with Schwarzschild geometry, where timelike circular orbits exist outside the light ring. The origin of this difference can be traced to the distinct matter configurations underlying the two geometries: the geometry considered here corresponds to a string-like matter distribution in four dimensions, for which the velocity of circular orbits increases with radius.

For $a\ll 1$, solving ${\rm v}(r)=1$  gives $\omega r_{\rm ph}\approx \pi/(2 a^2)$, which is the radius that we have previously identified as determining the core size of the star.
In the opposite limit, $a\gg 1$, one finds  $\omega r_{\rm ph}\approx 1/a$.
Evaluating  $1-e^{-\sigma(r_{\rm ph})}$ in the two opposite limits, we see that the
the photon circle encloses a fraction  of the total mass, which is approximately 63 per cent at small $a$ (since $1-e^{-\sigma(r_{\rm ph})}\approx 1-e^{-1}$), and 50 per cent at large $a$, when the star becomes very small 
(in this case $1-e^{-\sigma(r_{\rm ph})}\approx \tfrac12 a^2\omega^2 r_{\rm ph}^2=\tfrac12$).
The light ring therefore provides a geometric, coordinate-independent definition of the size of the star.

\medskip 
 All circular orbits are stable under radial perturbations; there is no ISCO (innermost stable circular orbit). Perturbing $r\to r=r+\delta r$ at fixed $\ell $ gives the equation
 \begin{equation}
 \delta\ddot r+\frac12\, e^{-4\sigma(r)}V''(r)\, \delta r=0\ .    \end{equation}
 Recall that dot is derivative in proper time. The equation in coordinate time is obtained using ${\cal E}=e^{2\sigma }\dot t$ or, equivalently, $d\tau^2=(1-{\rm v}^2) dt^2$. This gives
 $\delta r\propto e^{\ii\omega_rt}$ with
\begin{equation}
\omega_r^2=\frac12\, e^{-2\sigma }(1-{\rm v}^2)V''=2a^2\omega^2\Big[J_0^2+(1-{\rm v}^2)\,\big(J_0^2+J_1^2\big)\Big]_{x=\omega r}\,,
\label{wr}
\end{equation}
which is positive for every ${\rm v}<1$. This is to be contrasted with the orbit dynamics in the Schwarzschild geometry, where stable circular orbits end at the ISCO. 

\begin{figure}[t]
\centering
 \includegraphics[width=0.4\textwidth]{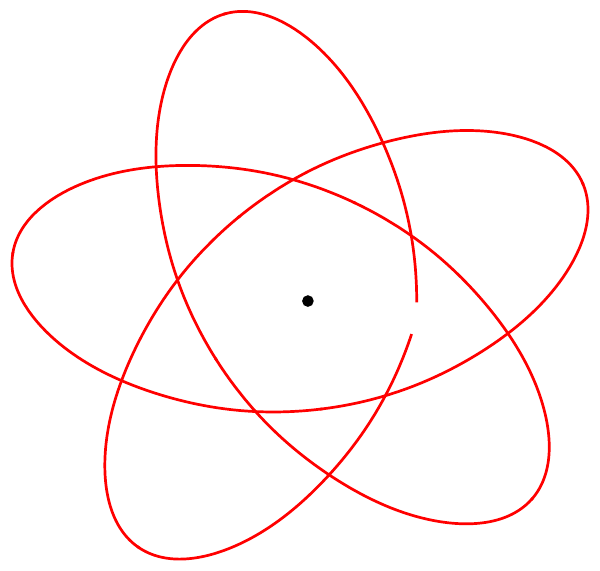}
 \caption{Orbit for $\ell  =\omega=1$, $a=0.08$, and ${\cal E}^2=1.1$. The particle oscillates between the radial turning points $r_{\rm min}=3.9$ and $r_{\rm max}=10.6$. The orbit exhibits precession, giving rise to an open-rosette trajectory.}
\label{fig:roseta}
\end{figure}

Non-circular orbits exhibit precession. 
 Near the origin ${\rm v}\approx  a\omega r$, $\Omega\to a\omega$ and $\omega_r\to 2a\omega=2\Omega$. The center acts as an isotropic harmonic oscillator, with potential $\tfrac12a^2\omega^2r^2$.
 Further out the ratio $\Omega/\omega_r$ grows
 so that the orbits are open rosettes advancing by $2\pi\Omega/\omega_r$ per radial oscillation. Figure \ref{fig:roseta} shows a representative orbit obtained numerically for $a=0.08$.

\subsection{Comparison with  boson stars supported by massive fields} 

For a massive free scalar field, regular solutions exist only for $\omega<m$, with an exponential tail $\sim e^{-\sqrt{m^2-\omega^2}\,r}$ and finite charge and mass \cite{Kaup,RB,Jetzer,SchunckMielke,LieblingPalenzuela}. The maximal mass scales like $M_{\rm Pl}^2/m$ in $3+1$ dimensions, so it diverges as $m\to0$. In the massless case considered here  there is no gap. The scalar field profile is a Bessel function with a power-law envelope $\sim r^{-1/2}\cos(\omega r-\pi/4)$.
Because the massless equations are scale invariant ($r\to\lambda r$, $\omega\to\omega/\lambda$ maps solutions to solutions), $\omega$ plays no dynamical role: the family is labeled by the single dimensionless amplitude $a$, with core size $r_c\sim\pi/(2a^2\omega)$, in contrast with the one-parameter mass--frequency curves of  stars
supported by massive fields. The confinement of massive particles is provided here by the growth of the redshift factor generated by the star itself.

 In the present case, the star does not consist of a localized nucleus surrounded by an exponentially decaying tail. Rather, it is a standing circular wave formed by an equal superposition of ingoing and outgoing waves that extend throughout space.
Nevertheless, the solution exhibits several characteristic features of a self-gravitating object.The coordinate components $T_{tt}$ and $T_{rr}$ of the stress tensor decay as $1/r$. However, the energy density measured by static observers, $\varepsilon\sim r^{-1}e^{-4a^2\omega r/\pi}$, is exponentially small outside the core of size $r_c\sim\pi/(2a^2\omega)$; the gravitational mass converges, $1-M/M_\infty=e^{-\sigma}$, with most of the mass inside the light ring, and the redshift factor generated by the star confines massive particles.
The scalar field neither disperses nor collapses to $r=0$; instead, it remains in equilibrium under its own gravitational field. This equilibrium is possible because the field has a time-dependent phase, $\psi\propto e^{\ii\omega t}$, which makes the stress tensor time independent.
\medskip

In the original four-dimensional theory \eqref{S4}, the solution is a cylindrical gravitational and scalar configuration, regular on the axis, representing a ``boson string'', with the $z$ direction being a flat translational direction. The standing wave in $\psi$ is analogous to the Kramer vacuum wave $J_0(\omega r)\cos\omega t$ \cite{Kramer} but with the gravitational wave replaced by a complex scalar, so that the geometry is now  static.

%------------------------------------------------------------------
\section{Exact time-dependent solutions}\label{sec:dynamics}
%------------------------------------------------------------------

\subsection{The breathing star}

We now consider the solution:
\begin{equation}
\psi=J_0(\omega r)\big(a\,e^{\ii\omega t}+b\,e^{\ii\varphi_0}e^{-\ii\omega t}\big)\,,\qquad a\ge b\ge0\,.
\label{breath}
\end{equation}
Computing the integral in \eqref{dyn}, we obtain
\begin{equation}
\sigma(t,r)=(a^2+b^2)\,\GG(x)-2ab\,\cos(2\omega t-\varphi_0)\;x\,J_0(x)J_1(x)\,,\qquad x=\omega r\; .
\label{sigbreath}
\end{equation}
 For $b=0$ the solution reduces to  the static star. The geometry oscillates in time with frequency $2\omega$. Since $xJ_0J_1\approx -\cos(2x)/\pi$ is bounded, at large $r$ the growth is that of the static star with $a^2\to a^2+b^2$, $\sigma\approx \frac2\pi(a^2+b^2)\,\omega r$, and the deficit angle tends to $2\pi$ for any $a$ and $b$. The curvature at the origin is
\begin{equation}
R(t,0)=-2\omega^2\big[a^2+b^2-2ab\cos(2\omega t-\varphi_0)\big]\,,
\end{equation}
oscillating between $-2\omega^2(a-b)^2$ and $-2\omega^2(a+b)^2$.

\subsection{An exact bounce}

A regular, finite-energy solution of the wave equation is obtained by the choice $\alpha(k)=a\,e^{-\epsilon k}$, $\beta(k)=0$ in the scalar field solution \eqref{foursol}, with $\epsilon >0$, and using 
$$
\int_0^\infty dk\,e^{-sk}J_0(kr)=(r^2+s^2)^{-1/2}\ ,
$$ 
with $s=\epsilon-\ii t$. This gives
\begin{equation}
\psi(t,r)=\frac{a}{\sqrt{r^2+(\epsilon-\ii t)^2}}\, .
\label{pulse}
\end{equation}
The denominator never vanishes for real $(t,r)$, so $\psi$ is smooth for all times. The integrals in \eqref{dyn} can be evaluated in closed form: 
\begin{equation}
\boxed{\;\sigma(t,r)=\frac{a^2}{4\epsilon ^2}\, \left[1+\frac{r^2-t^2-\epsilon^2}{\sqrt{(r^2+\epsilon^2-t^2)^{\,2}+4\epsilon^2t^2}}\right]\;}
\label{sigpulse}
\end{equation}
This  gives an exact,  regular solution of three-dimensional Einstein gravity coupled to a massless complex scalar field. 
It satisfies the boundary condition $\sigma(t,0)=0$.

The corresponding Killing energy is finite,
\begin{equation}
E=\int\sqrt{-g}\,(-T^t{}_t)\,d^2x=
\frac{2\pi}{\kappa_3^2} \int_0^\infty dr\,r\big(|\pa_t\psi|^2+|\pa_r\psi|^2\big)=\frac{2\pi}{\kappa_3^2}\,  \sigma(t,\infty)=\frac{2\pi}{\kappa_3^2}\, \eta\ ,\quad \eta \equiv \frac{a^2}{2\epsilon^2}\, .
\end{equation}
For finite $E$ the geometry is asymptotically conical, with mass (the deficit angle at infinity \cite{DJtH}) 
\begin{equation}
M=\frac{2\pi}{\kappa_3^2}\big(1-e^{-\eta}\big)<\frac{2\pi}{\kappa_3^2}\,.
\label{Mexp}
\end{equation}
This equation is the $2+1$-dimensional version of the bound on the gravitational Hamiltonian derived by Ashtekar and Varadarajan \cite{AshtekarVarad}, 
and is related to Thorne's cylindrical energy \cite{Thorne}.
 The critical value is reached only in the limit $E\to\infty $. This occurs in the case of  the static star, for which $E=\frac{2\pi}{\kappa_3^2}\, \sigma(\infty)=\infty$.

The solution also has a finite $U(1)$ charge. The global $U(1)$ symmetry $\psi\to e^{\ii\alpha}\psi$ leads to the conserved current 
 $$
 J^i=\frac{\ii}{\kappa_3^2}\sqrt{-g}\,g^{ij}(\bar\psi\pa_j\psi-\psi\pa_j\bar\psi)\ .
 $$
The Noether charge is therefore
\begin{equation}
Q=2\pi\int_0^\infty J^t(0,r)\, dr =\frac{2\pi }{\kappa_3^2}\, a^2\int_0^\infty \frac{2\epsilon\, r}{(r^2+\epsilon^2)^2} dr=\frac{2\pi }{\kappa_3^2}\, \frac{a^2}{\epsilon }\ ,
 \end{equation}
which is finite for $\epsilon>0$. This may be compared with the static star, where $J^t = \frac{2a^2}{\kappa_3^2}\, \omega r J_0(\omega r)^2$, which implies a divergent $Q$.

Physically, the solution describes an imploding circular shell that reaches the origin at $t=0$, bounces, and subsequently re-expands to infinity.
 For $|t|\gg\epsilon$ and $r-|t|=O(\epsilon)$, one has
 \begin{equation}
 \sigma\approx \frac{\eta }{2}\left[1+\frac{r-|t|}{\sqrt{(r-|t|)^2+\epsilon^2}}\right]\ .
 \end{equation}
 This describes a smooth step of width $\epsilon$ moving along $r=|t|$: the interior is flat ($\sigma=0$) and the exterior is a cone with deficit angle $2\pi(1-e^{-\eta })$. 
  The scalar curvature at the origin is finite for any $t$,
  $$
  R(t,0)=-\frac{2 a^2}{(t^2+\epsilon^2)^2}\ .
  $$
  The absolute value of the scalar curvature reaches its maximum at $t=0$, when the imploding circular shell reaches the origin.

\medskip

An interesting direction for future work is the study of collisions of scalar shells. A key advantage of the present model is that the scalar field satisfies a linear wave equation, whose general regular solution is given by the mode expansion (24). This makes it possible to construct configurations involving several scalar wave packets, and hence to investigate the evolution and collision of multiple shells within the same framework. Once the scalar field is specified, the geometry is determined by the constraint equations (26), so that the gravitational backreaction can be obtained by integration. The model therefore provides an analytically tractable setting for studying the nonlinear gravitational dynamics of colliding scalar shells, including the redistribution of energy and the geometry resulting from their interaction.

\section*{Acknowledgments}
JGR acknowledges financial support from  grant PID2025-169343NB-C22 funded by MICIU/AEI/10.13039/501100011033.

\end{document}